\documentclass[onecolumn,oneside,12pt,aps,prd,nobibnotes,noshowpacs,noshowkeys,
superscriptaddress,nofootinbib,notitlepage,centertags]{revtex4-2}
\usepackage{graphicx,graphics,color,epsfig}
\usepackage{amsmath,amsfonts,amssymb}
\usepackage[colorlinks=true,linkcolor=blue,citecolor=blue,urlcolor=blue,
breaklinks=true]{hyperref}
\usepackage{verbatim}
\usepackage{latexsym}
\usepackage{dcolumn}
\usepackage{bm}
\usepackage{natbib}
\usepackage[T2A]{fontenc}
\usepackage[utf8]{inputenc}
\usepackage[english,russian]{babel}
\usepackage[utf8]{inputenc}

\begin{document}
\title{On estimates of the masses and mixing parameters of active and sterile
neutrinos\footnote{Talk at the 8th International Conference on Particle Physics
and Astrophysics  (ICPPA-2026), Moscow, Russia, October 27--30, 2026. 
https://indico.particle.mephi.ru}}
\author{V.~V. Khruschov}
\email{khruschov{\_}vv@nrcki.ru}
\affiliation{National Research Center ``Kurchatov Institute'',
Kurchatov~place~1, 123182~Moscow, Russia}
\author{S.~V. Fomichev}
\email{fomichev{\_}sv@nrcki.ru}
\affiliation{National Research Center ``Kurchatov Institute'',
Kurchatov~place~1, 123182~Moscow, Russia}

\begin{abstract}
An analysis of available experimental and observational data, as well as some
theoretical assumptions related to the masses and mixing angles and mixing
phases of active and sterile neutrinos was conducted. Based on these
experimental and theoretical results and the analysis, estimates of the masses
and mixing parameters of active and sterile neutrinos were obtained. These
estimates can be used in calculating the characteristics of neutrino
processes.
\end{abstract}

\keywords{neutrino mass, mixing angle, CP phase, active and sterile neutrinos,
neutrino oscillations, seesaw mechanism, heavy sterile neutrinos, Standard
Model.}

\pacs{14.60.Pq, 14.60.Lm, 14.60.St, 95.35.+d}

\maketitle

\section{INTRODUCTION}
\label{sec1}

Quantum gauge theories of the electromagnetic, strong, and weak interactions
are used in the Standard Model (SM) to calculate the characteristics of
quark and lepton interactions, with the numerical values of the SM free
parameters being specified phenomenologically based on available experimental
data \cite{1,2}. In the extended SM ($\nu$SM) with massive active neutrinos
(ANs) (in the SM, neutrinos are massless), the number of parameters is
twenty-eight (for Majorana neutrinos), while in the SM there are nineteen. The
$\nu$SM constants include twelve quark and lepton masses, ten left-handed
quark and neutrino mixing angles and phase shifts, three coupling constants of
the electromagnetic, strong, and weak interactions, the W-boson mass, the
Higgs boson mass, and the value of the angle $\theta_{QCD}$ associated with CP
violation in quantum chromodynamics. Knowing the precise values of these
parameters and the possible relationships between them is of great importance
when calculating the characteristics of processes involving fundamental
particles, as well as for constructing a future Grand Unified Theory (GUT).
A theory with the gauge group $SO(10)$ could be chosen, as an example, as an
acceptable variant of GUT. It was proposed as one of the first GUTs
\cite{GUTSO10}, and remains an acceptable candidate so far. Its advantages
include an optimal set of fermions in the fundamental representation
(including the right-handed neutrino) and suitable schemes for spontaneous
symmetry breaking down to the level of the SM gauge symmetry. This theory also
naturally explains nonzero neutrino masses, which is confirmed by experimental
data on neutrino oscillations \cite{est3}.

Note that the intermediate model arising from the reduction of the $SO(10)$
group to the SM symmetry group $U(1)_{Y}\times SU(2)_L\times SU(3)_c$ has the
gauge symmetry $U(1)_{B-L}\times SU(2)_R\times SU(2)_L$ and is currently used
to consider possible generalizations of the SM in the electro-weak sector.
This is the so-called left-right symmetric model of electro-weak and
ultra weak interactions, which should be mediated by the photon and the left-
and right-handed W- and Z-bosons. The main challenge in experimentally testing
the left-right model is the detection of right-handed W- and Z-bosons.

Experimental searches for right-handed (sterile (SNs)) neutrinos with masses
on the order of 1~eV are currently underway. This is primarily due to observed
anomalies in experimental neutrino oscillation data at short distances from
the source (SBA). A number of studies have attributed SBAs to the presence of
one or more light SNs. However, recently, both the reliability of some
experimental SBA data  and the existence of light SNs have been
questioned (see, for example, \cite{kop21,ac5,el5,ha5,gi5,ach5}).
Nevertheless, the future SBN and DUNE experiments will continue to search for
light SNs. These SNs were first proposed to interpret the results of the
LSND/MiniBooNE experiments, where an excess of electron neutrinos was
observed, possibly indicating the existence of sterile neutrinos
($m\sim1$~eV). However, MicroBooNE partially does not confirm the MiniBooNE
signal, so the question of the existence of an accelerator anomaly remains
\cite{MicroBooNe}. BEST (BNO) confirmed the "gallium anomaly" and a strong
$\nu_e$ deficit, indicating a very rapid their disappearance
("sterile transition") \cite{bar1}. However, IceCube found no signs of sterile
neutrinos and closed a huge part of the parameter space for masses
$0.1$ -- $10$~eV \cite{IceCube}. The Daya Bay, RENO, and Double Chooz
experiments placed very tight constraints on the mixing parameters, virtually
eliminating a significant part of the region where light sterile neutrinos
would reside \cite{7}.

The results of the PROSPECT experiment also do not confirm the existence of
light SNs. PROSPECT (Precision Reactor Oscillation and SPECTrum experiment) is
a fundamental physics experiment studying the properties of electron
antineutrinos produced during nuclear reactor operation. The setup is
located 7-13 meters from the core of the HFIR high-flux reactor at Oak Ridge
National Laboratory (USA). The main goal of the experiment is to search
for "sterile" neutrinos, which do not interact with matter (except gravity).
Based on the obtained results, it is being tested whether ordinary
antineutrinos convert (oscillate) into sterile states at short distances from
the reactor. The spectrum of $^{235}\text{U}$ and the precise energy of
antineutrinos produced during the fission of uranium-235 are being measured.
This helps to understand why the actual particle flux from reactors often does
not match theoretical calculations (the so-called "reactor antineutrino
anomaly"). The PROSPECT detector is unique as it is one of the few large-scale
neutrino detectors operating on the Earth's surface without deep underground
burial (which is typically required for protection against cosmic rays). The
detector has proven the capability of reliable real-time operation at the
Earth's surface. It is a 4-ton segmented apparatus filled with a liquid
scintillator doped with lithium-6 ($^6\text{Li}$). Antineutrinos are detected
via the inverse beta decay reaction. This process produces a positron and a
neutron, which create a flash of light inside the detector. The detector is
divided into cells, allowing precise identification of the exact interaction
point and filtering out background noise from cosmic radiation. The primary
result of the PROSPECT-I experiment to date is the disproof of the existence
of light sterile neutrinos (SNs) within the investigated energy range
\cite{and1}. The positron energy spectra obtained from six different zones of
the detector (at varying distances from the reactor) proved to be
statistically identical. If oscillations into a sterile state were occurring,
the spectra would differ.

The goal of this paper is to select specific values for the masses and mixing
parameters of ANs and heavy SNs (heavy sterile neutrinos are also known as
heavy neutrinos (HN) and heavy neutral leptons (HNL)), which, on the one hand,
do not contradict with existing experimental and observational data, and, on
the other hand, could contribute to the discovery of new properties of
neutrinos and their interactions. This paper utilizes known relations for the
effective mass of the electron neutrino in beta decay, for the masses of heavy
SNs in a model using the seesaw mechanism, and relations for the elements of
the ANs and heavy SNs mixing matrix that follow from the unitarity condition.
The following section~\ref{sec2} presents the obtained experimental data
related to the masses and mixing parameters of ANs, and Section~\ref{sec3}
presents currently available experimental constraints on the masses and mixing
parameters of heavy SNs. Section 4 presents estimates of the masses and mixing
parameters of heavy SNe based on the type 1 seesaw model. The conclusion
highlights some of the results of this work that can be used in calculating
the characteristics of processes involving neutrinos.

\section{PHENOMENOLOGICAL VALUES OF MASSES AND MIXING PARAMETERS OF ACTIVE
NEUTRINOS}
\label{sec2}

The mixing angles and phases of ANs are included in the
Pontecorvo--Maki--Nakagawa--Sakata mixing matrix $U_{PMNS}$. This matrix
describes the transition from particle states with a certain mass to states
with a certain flavor, which directly participate in weak interactions.
$U_{PMNS}$ contains a unitary 3-times-3 matrix V, which in the standard
parametrization \cite{7} has the form:
\begin{equation}
V=\left(\begin{array}{ccc}
c_{12}c_{13} & s_{12}c_{13} & s_{13}e^{-i\delta}\\
-s_{12}c_{23}-c_{12}s_{23}s_{13}e^{i\delta} &
c_{12}c_{23}-s_{12}s_{23}s_{13}e^{i\delta} & s_{23}c_{13}\\
s_{12}s_{23}-c_{12}c_{23}s_{13}e^{i\delta} &
-c_{12}s_{23}-s_{12}c_{23}s_{13}e^{i\delta} & c_{23}c_{13}
\end{array}\right),
\label{V-matrix}
\end{equation}
where $c_{ij}\equiv\cos\theta_{ij}, s_{ij}\equiv\sin\theta_{ij}$,
$U_{PMNS}=VP$, $P=\{\exp(i\phi_{1}),\,\exp(i\phi_{2}),\,1\}$,\,
$\delta\equiv\delta_{CP}$ is the Dirac phase associated with CP violation in
the lepton sector, while $\phi_{1}$ and $\phi_{2}$ are Majorana phases
associated with CP violation in the case where neutrinos are Majorana in
nature.

Within the SM framework, neutrinos are considered as massless particles, which
was previously consistent with experimental data. However, the discovery of
neutrino oscillations necessitated the introduction of nonzero neutrino
masses. Therefore, the $\nu$SM contains additional parameters of the neutrino
sector compared to the SM, namely, neutrino masses, as well as their mixing
angles and phases. These parameters are determined phenomenolo\-gi\-cal\-ly, 
using the characteristics of various processes involving neutrinos. The most
accurate values of the parameters were obtained in neutrino oscillation
processes. These include two values of the squared neutrino mass differences
$\Delta m_{ij}^2=m_i^2-m_j^2$ for solar and atmospheric neutrinos, three
mixing angles, and the Dirac mixing phase \cite{7}. Note that these are
fundamental constants of the SM. In oscillation experiments, it is impossible
to measure the absolute values of neutrino masses, nor the Majorana mixing
phases.

Let us present the currently available parameters of neutrino oscillations
(see, for example, \cite{est3}) at the $1\sigma$ level, which determine the
flavor oscillations of three ANs for the case of the normal order
($\rm NO,\,m_1<m_2<m_3$) of the neutrino mass spectrum:
\begin{subequations}
\begin{equation}
\sin^2{\theta_{12}}=0.308^{+0.012}_{-0.011}\,,\qquad
\sin^2{\theta_{23}}=
0.470^{+0.017}_{-0.013}\,\,(\rm NO), \tag{2a}
\end{equation}
\begin{equation}
\sin^2{\theta_{13}}= 0.02215^{+0.00056}_{-0.00058}\,\,(\rm NO), \qquad
\delta/^{\,\circ}=212^{+26}_{-41}\,\,(\rm NO), \tag{2b}
\end{equation}
\begin{equation}
\Delta m_{21}^2/10^{-5}\,{\text{эВ}}^2=7.49^{+0.19}_{-0.19}\,,\qquad
\Delta m_{31}^2/10^{-3}\,{\text{эВ}}^2=2.513^{+0.021}_{-0.019}\,\,(\rm NO).
\tag{2c}
\end{equation}
\label{dat}
\end{subequations}

Three types of experimental data are sensitive to the absolute neutrino mass
scale: beta decay data, neutrinoless double beta decay data, and cosmological
data related to the sum of neutrino masses, which influences the
characteristics of the expanding universe. Each type of data is used to
measure a specific observed neutrino mass, namely, the average (cosmological)
neutrino mass $m_C$, the beta-decay neutrino mass $m_{\beta}$, and the
effective neutrino mass $m_{2\beta}$:
\begin{equation}
\label{mc}
3m_C=\sum_{i=1,2,3}m_i,
\end{equation}
\begin{equation}
\label{mb}
m_{\beta}^2=\sum_{i=1,2,3}|U_{ei}|^2m_i^2,
\end{equation}
\begin{equation}
\label{mbb}
m_{2\beta}=\bigg|\sum_{i=1,2,3}U_{ei}^2m_i\bigg|,
\end{equation}
where $U_{ei}$ are the corresponding matrix elements of the
Pontecorvo--Maki--Nakagawa--Sakata matrix $U_{PMNS}$.

Experimental limits on the values of $m_C$, $m_{\beta}$, and $m_{2\beta}$ at
90\% CL \cite{est3} are known: $m_C<0.013-0.1$~eV \cite{ref15,ref29,ref5},
$m_{\beta}<0.45$~eV \cite{ref6}, $m_{2\beta}<0.028-0.122$~eV \cite{ref3,ref2},
where the last limit can be increased to $0.079-0.180$~eV to account for the
uncertainty in the values of nuclear matrix elements.

In papers \cite{ZFKh,9,10}, the neutrino mass values for the NO case of their 
mass spectrum and for the inverse order (IO) were adopted at the 
phenomenological level. For the NO case, these values are 
$m_1\approx 0.0015$~eV, $m_2\approx 0.0088$~eV, and $m_3\approx0.0497$~eV
\footnote{The same mass values are given in paper \cite{arXiv250922108v2}
within the framework of a model with non-holomorphic modular symmetry}. For
the neutrino mass spectrum, the NO case was chosen as the main variant in
papers \cite{9,10}. The given neutrino mass values do not contradict the
existing constraints on the observed masses (\ref{mc}), (\ref{mb}), and
(\ref{mbb}), which were discussed above. Recent cosmological observations
\cite{ref29,ref5,ref4,ref11,ref22,ref31} also support the NO neutrino mass
spectrum with a sum of AN masses near 0.06 eV. Given the current accuracy of
experimental values of neutrino mass observables, we can use AN masses in
rounded values in eV as $m_1=0.001$, $m_2=0.009$, and $m_3=0.05$. It is also 
easy to obtain the following estimates of the neutrino mass observables $m_C$ 
and $m_{\beta}$ in eV \cite{RHN}, which are consistent with the constraints on
these mass observables ($m_{2\beta}$ depends on the unknown phases
$\alpha_{CP}$ and $\beta_{CP}$): $m_C \approx 0.02$, $m_{\beta}\approx 0.01$.
Note that in previous works, for example, \cite{9,10,KhFom}, the values
$\delta_{\rm CP}=1.1\pi$ were used. Given the above experimental values for
$\delta_{\rm CP}$, it seems possible to further use the value
$\delta_{\rm CP}=\pi$ as an approximation for $U_{PMNS}$.

\section{SOME EXPERIMENTAL LIMITS ON THE MASSES AND MIXING PARAMETERS OF HEAVY 
STERILE NEUTRINOS}
\label{sec3}

The generation of ANs masses via the Higgs boson-neutrino coupling requires
very small Yukawa coupling constants. This fact is the main reason for using
the seesaw mechanism to generate ANs masses. This mechanism requires the
presence of heavy Majorana neutrinos, which must be singlets of the SM gauge
group $SU(3)_{c}\times U(1)_{Y}\times SU(2)_L$. Therefore, such neutrinos are
called sterile. The masses of heavy SNs can, in principle, range widely from
about 10~eV to $10^{16}$~GeV. A number of experimental constraints on the
characteristics of heavy neutrinos are currently known. For example,
constraints on the possible existence of heavy neutrinos with masses in the
region of the order of 1~GeV and smaller follow from results obtained in meson 
decays \cite{ab1}, in beta decay \cite{ach5}, and in neutrinoless double beta 
decay \cite{ref3}. At higher energies, constraints are achieved by obtaining 
precise data for electro-weak processes at accelerators \cite{yi1}. At the 
KATRIN facility with improved sensitivity, using the TRISTAN detector, the 
best constraints among laboratory experiments were found for the mixing angle 
of SNs with ANs in the model with a single steryle neutrino at a level of
$sin^2\theta\sim 10^{-5}$ in the SN mass range of 4-13~keV \cite{ach5}.

Due to the large difference in the masses of heavy SNs and ultralignt ANs, 
small mixing angles between them should be expected. This fact can be taken 
into account phenomenologically using the values of the matrix elements of the 
matrices included in the parameterization (\ref{eq_Umix}) given below for the 
matrix $U_{\rm mix}$ (this is done, for example, for the (3+3)-model 
\cite{9,10}, which includes three known ANs $\nu_a$ ($a=e,\mu,\tau$) and three 
heavy neutrinos: the sterile neutrino $\nu_s$, the hidden neutrino $\nu_h$, 
and the dark neutrino $\nu_d$). The model under consideration contains six 
flavor states and six mass states, and the transitions between them are 
handled by a $6\!\times\!6$ mixing matrix $U_{\rm mix}$, or the generalized
Pontecorvo--Maki--Nakagawa--Sakata matrix $U_{\rm GPMNS}\equiv U_{\rm mix}$.
$U_{\rm mix}$ can be expressed as a matrix product $V_{\rm mix}\!P$, where $P$
is a diagonal matrix containing the Majorana CP phases $\phi_i$
($i=1,\dots,5$) and having the form
$P={\rm diag}\{e^{i\phi_1},\dots,e^{i\phi_5},1\}$. Since only neutrino 
oscillations are considered in this paper, the phases $\phi_i$ can be set 
equal to zero. We denote the Dirac CP phases as $\delta_i$ and $\kappa_j$, and 
the mixing angles as $\theta_i$ and $\eta_j$, where 
$\delta_1\equiv\delta_{\rm CP}$, $\theta_1\equiv\theta_{12}$, 
$\theta_2\equiv\theta_{23}$, and $\theta_3\equiv\theta_{13}$.

For compactness of the formulas, we introduce the symbols $\nu_b$ and 
$\nu_{i'}$ for the sterile left flavor fields and sterile left mass fields, 
respectively. The fields $\nu_b$ with index $b$ contain the fields $\nu_s$, 
$\nu_h$, and $\nu_d$, and $i'$ denotes the set of indices $4$, $5$, and $6$. 
The matrix $U_{\rm mix}$ can be represented through the $3\!\times\!3$ 
matrices $R$, $T$, $V$, and $W$ as follows:
\begin{equation}
\left(\begin{array}{c}\nu_a\\ \nu_b \end{array}\right)=
U_{\rm mix}\left(\begin{array}{c}\nu_i\\ \nu_{i'}\end{array}\right)\equiv
\left(\begin{array}{cc}R&T\\ V&W\end{array}\right)
\left(\begin{array}{c}\nu_i\\ \nu_{i'}\end{array}\right).
\label{eq_Umix}
\end{equation}

At this stage of the research, we can limit ourselves to the minimum possible 
number of parameters of the matrix $U_{\rm mix}$, which allows us to determine 
the main properties of the model. We choose the matrix $R$ in the form of 
$R=\varkappa U$, where $U_{\rm PMNS}\equiv U$ ($UU^+=I$), and 
$\varkappa\approx 1$. The matrix $T$ in equation~(\ref{eq_Umix}) should be a 
small matrix as compared to matrix $U$, for example, 
$T=\sqrt{1-\varkappa^2}\,a$, where $a$ is an arbitrary unitary 
$3\!\times\!3$ matrix ($aa^+=I$), and then the matrix $U_{\rm mix}$ can be 
written in the following form:
\begin{equation}
U_{\rm mix}=\left(\begin{array}{cc}R&T\\ V&W\end{array}\right)\equiv
\left(\begin{array}{cc}\varkappa U&\sqrt{1-\varkappa^2}\,a\\
\sqrt{1-\varkappa^2}\,bU&\varkappa c \end{array}\right),
\label{eq_Utilde}
\end{equation}
where $b$ is also an arbitrary unitary $3\!\times\!3$ matrix ($bb^+=I$), and 
$c=-ba$. Under these conditions, the matrix $U_{\rm mix}$ is unitary 
($U_{\rm mix}U_{\rm mix}^+=I$). To simplify the form of $U_{\rm mix}$ and 
reduce the number of its parameters, we set $b=-a^{-1}$. With this choice of 
$b$, the matrix $c$ is equal to the identity $3\!\times\!3$ matrix, i.e. in 
this case sterile neutrinos mix only with the participation of active 
neutrinos. The parametrization $U_{\rm mix}$ given by 
equation~(\ref{eq_Utilde}) and first introduced in \cite{9}, may be reduced to 
a special case of the well-known Casas-Ibarra parametrization \cite{ca1}.

\section{MASSES AND MIXING PARAMETERS OF HEAVY STERILE NEUTRINOS IN THE SEESAW 
MODEL}
\label{sec4}

A fundamental question in neutrino physics is the nature of neutrino mass
generation. Until a definitive theory of this phenomenon is developed, the
question can be considered at a phenomenological level. The most suitable
model for this is the seesaw model, which explains the small masses of active
neutrinos by the presence of right-handed neutrinos with large masses.
Following the work of \cite{RHN} for estimating the masses of heavy neutrinos, 
we restrict ourselves to the use of the seesaw model of type 1 with three 
heavy neutrinos. In this case, the masses of light ANs $M''_{\nu}$ are related 
to the masses of heavy SNs as follows:
\begin{equation}
M''_{\nu}=-M_D^TM_R^{-1}M_D,
\label{eq_for1}
\end{equation}
where $M_D$ is the mass matrix of Dirac neutrinos and $M_R$ is the sterile 
neutrinos mass matrix. This introduces at least one new scale, related to the 
masses of heavy sterile neutrinos. We choose the matrix $M_D$ proportional to 
the mass matrix of charged leptons \cite{ref10,ref13,ref37}, as 
$M_D=\sigma m_\ell$, where $m_\ell={\rm diag}\{m_e,\,m_{\mu},\,m_{\tau}\}$, 
and assume that $M_R$ corresponds to the diagonal matrix of sterile neutrinos 
mass ${\rm diag}\{M_1,\,M_{2},\,M_3\}$. Then we will use simple formulas for 
the masses of active neutrinos (in this case, most likely, the values of 
constant $\kappa$ are of the order of unity) \cite{RHN}:
\begin{equation}
\label{forn}
m_{\nu i}=\kappa\frac{m_{\ell i}^2}{2M_i}.
\end{equation}
Substituting the values of the neutrino masses $m_i$ given earlier into the
equation (\ref{forn}), we obtain the following estimates for the quantities
$M_1$, $M_2$, $M_3$ ($1$~EeV = $10^{18}$~eV):
\begin{equation}
M_1\approx 81.6\kappa \; \text{TeV},\,\, M_2\approx 0.6343\kappa \;
\text{EeV},\,\, M_3\approx 31.8294\kappa \; \text{EeV}.
\label{mne}
\end{equation}
Thus, the mass scale of heavy SNs $M_C$ can be determined:
\begin{equation}
\label{hmc}
3M_C=\sum_{i=1,2,3}M_i,
\end{equation}
After which, taking into account the relations from the work \cite{xiz}, 
one can find a particular solution for the mixing matrix of ANs and SNs 
(equation~(\ref{eq_Utilde})):
\begin{equation}
\label{mix1}
a\approx iU,\quad \varkappa\approx\sqrt{\frac{M_C}{M_C+m_C}},\quad
\sqrt{1-\varkappa^2}\approx\sqrt{\frac{m_C}{M_C+m_C}}.
\end{equation}
In this case, the numerical value of the quantity $\sqrt{m_C/M_C}$ for
$\kappa=2$ is on the order of $10^{-10}$.
It is quite possible that heavy SNs with masses $M_2$ and $M_3$ can decay in
timescales shorter than the lifetime of the Universe, and therefore they can
currently only be produced through processes at ultra-high energies. Heavy
neutrinos with masses $M_1$ may be stable if, for example, they are odd with
respect to the additional discrete symmetry $Z_2$, and may be part of cold
dark matter.

\section{CONCLUSION}
\label{sec5}

When transitioning to a GUT more general than the $\nu$CM model, the theory
will depend on a small number of constants, which will lead to relationships
between the $\nu$CM constants. Therefore, the search for relationships between
the currently known $\nu$CM parameters is of interest not only for the theory
but also for the use of the found relationships in practical applications. The
presence of such relationships will indicate possible paths for further
development of the theory.

In addition, the estimates of the neutrino masses and mixing parameters
presented in this paper may have practical significance for the interpretation
of experimental data related to neutrino processes (especially at high
energies).

\end{document}